\documentclass[10pt,a4paper]{article}

\usepackage[margin=2cm]{geometry}
\usepackage{enumerate}
\usepackage[utf8]{inputenc}
\usepackage{amsmath,amssymb,tabu}
\usepackage{subdepth}
\usepackage{color}
\usepackage{calc}
\usepackage{tikz}
\usetikzlibrary{positioning,arrows,decorations.pathreplacing,shapes}
\usetikzlibrary{calc}
\usepackage{multirow}
\usepackage{boxedminipage}
\usepackage{xifthen}
\usepackage{tabularx}
\usepackage{xcolor}
\usepackage{setspace}
\usepackage{authblk}
\usepackage{amsthm}

\usepackage{mathtools}
\usepackage[normalem]{ulem}
\usepackage{mathpazo}
\usepackage{enumitem}

\usepackage{caption, subcaption}

\usepackage{algorithm}
\usepackage{algpseudocode}

\algdef{SE}[SUBALG]{Indent}{EndIndent}{}{\algorithmicend\ }%
\algtext*{Indent}
\algtext*{EndIndent}
\makeatletter
\newcommand{\LState}[1]{\State\parbox[t]{\dimexpr\linewidth-\ALG@thistlm}{%
  \setlength{\abovedisplayskip}{4pt}\setlength{\belowdisplayskip}{2pt}%
  \setlength{\abovedisplayshortskip}{2pt}\setlength{\belowdisplayshortskip}{2pt}%
  \strut #1}}
\makeatother
\usepackage{hyperref}

\hypersetup{
  linkcolor  = blue,
  citecolor  = blue,
  colorlinks = true,
}

\usepackage[capitalise]{cleveref}

\newcommand{\ignore}[1]{}

\newcommand{\R}{\mathbb{R}}

\newcommand{\M}{\mathcal{M}}
\newcommand{\mc}[1]{\mathcal{#1}}

\newcommand{\I}{\mathcal{I}}

\newcommand{\z}{\mathbf{z}}

\newcommand{\vc}[1]{\mathbf{#1}}

\newcommand{\eps}{\varepsilon}

\newcommand{\one}{\mathbf{1}}

\allowdisplaybreaks
\newcommand{\dkl}{D_{\operatorname{KL}}}

\newcommand{\OPT}{\mathrm{OPT}}
\newcommand{\OPTCP}{\mathrm{OPT}_{\mathrm{CP}}}
\newcommand{\norm}[1]{\left\lVert#1\right\rVert}
\newcommand{\ba}{\Bar{\alpha}}
\newcommand{\bx}{\Bar{x}}

\DeclareMathOperator*{\argmax}{argmax}
\renewcommand{\Cap}{\operatorname{Cap}}

\newtheorem{theorem}{Theorem}[section]
\newtheorem{lemma}[theorem]{Lemma}

\newtheorem{corollary}[theorem]{Corollary}
\newtheorem{fact}[theorem]{Fact}

\newtheorem{definition}[theorem]{Definition}

\crefname{fact}{Fact}{Facts}
\crefname{claim}{Claim}{Claims}
\crefname{observation}{Observation}{Observations}
\crefname{conjecture}{Conjecture}{Conjectures}
\crefname{problem}{Problem}{Problems}

\newenvironment{proof}[1][]{\par \noindent {\bf Proof #1}\ }{\hfill$\Box$\par \vspace{11pt}}

\usepackage[backend=biber, style=alphabetic]{biblatex}
\usepackage[textsize=tiny,textwidth=2cm,color=green!50!gray]{todonotes} %,disable

\title{An $e^{2d}$-Approximation Algorithm for Determinant Maximization under Matroid Constraints}
\author{Aditi Laddha \thanks{aditiladdha5@gmail.com}}
\begin{document}

\maketitle

\begin{abstract}
Given vectors $v_1, \ldots, v_n \in \R^d$ and a matroid $\M = (E, \I)$ with rank $r \geq d$, the determinant maximization problem asks for a basis $S$ of $\M$ that maximizes
\begin{equation*}
    \det\left(\sum_{i\in S} v_i v_i^\top\right).
\end{equation*}
We show that the convex relaxation introduced by \cite{madan2020maximizing} gives an $e^{2d}$-approximation of the optimal value. Our proof constructs a completely log-concave distribution on the bases of $\M$ whose expected determinant is at least $e^{-2d}$ times the value of the relaxation. Moreover, we make this bound algorithmic: for rational vectors, we give a randomized polynomial-time algorithm that, for any $\varepsilon > 0$, returns a basis $B$ with determinant at least $e^{-2d-\varepsilon} \cdot \OPT$ with high probability.
\end{abstract}

%%%%%%%%%%%%%%%%%%%%%%%%%%%%%%%%%%%%%%%%%%%%%%%%%%%%%%%%%%%%%%%%%%%%%%%%%%%%
\section{Introduction}\label{sec:intro}
%%%%%%%%%%%%%%%%%%%%%%%%%%%%%%%%%%%%%%%%%%%%%%%%%%%%%%%%%%%%%%%%%%%%%%%%%%%%

In an instance of the \emph{determinant maximization} problem, we are given vectors $v_1,\ldots,v_n\in\R^d$ and a matroid $\M = (E, \mc{I})$ with rank $r\geq d$, and the goal is to find a basis $S$ of $\M$ that maximizes $\det\left(\sum_{e\in S}v_ev_e^\top\right)$. Geometrically, the determinant measures how well the selected vectors span the ambient space, capturing the volume they generate in all $d$ directions. This objective arises in a range of applications, including D-optimal experimental design in statistics~\cite{pukelsheim2006optimal}, the largest simplex problem in convex geometry~\cite{khachiyan1995complexity,nikolov2015randomized}, MAP inference for determinantal point processes~\cite{kulesza2012determinantal}, and Nash social welfare in fair allocation~\cite{anari2016nash}. Matroid constraints provide a unified way to encode restrictions on the selected elements, encompassing cardinality and partition constraints as well as more general budget, feasibility, and fairness requirements.

Even under a cardinality constraint, the problem is NP-hard to approximate within a factor $c^d$ for some constant $c>1$~\cite{civril2013exponential,summa2014largest}, so an $e^{O(d)}$-approximation is essentially the best one can hope for. For the uniform matroid of rank $d$, Khachiyan~\cite{khachiyan1995complexity} gave a $d^{O(d)}$-approximation, and Nikolov~\cite{nikolov2015randomized} improved it to $e^{d+o(d)}$ by rounding a convex relaxation.

For more general constraints, the first progress came from \emph{estimation} algorithms, which approximate the optimal value without necessarily producing a feasible solution. Nikolov and Singh~\cite{nikolov2016maximizing} introduced a geometric convex program for partition matroids and, using Gurvits' capacity inequality~\cite{gurvits2007van}, obtained an $e^{r+o(r)}$-estimation when $r\le d$. Subsequent generalizations of Gurvits' inequality to real-stable and completely log-concave polynomials~\cite{anari2017generalization,straszak2017real,anari2018log} extended this approach to arbitrary matroids, yielding an $e^{2r}$-estimation for matroids of rank $r$ (see~\cite{madan2020maximizing}). This bound becomes less useful when $r$ is much larger than $d$. To obtain a guarantee independent of the matroid rank, Madan, Nikolov, Singh, and Tantipongpipat~\cite{madan2020maximizing} introduced the convex relaxation studied in this paper and showed that it gives an $O(d)^d$-estimation for arbitrary matroids.

Several works have addressed the challenge of turning these estimation guarantees into algorithms that output a basis. Ebrahimi, Straszak, and Vishnoi~\cite{ebrahimi2020subdeterminant} used anti-concentration to obtain approximation algorithms for partition and regular matroids, with guarantees depending on the number of vectors. Madan et al.~\cite{madan2020maximizing} exploited the sparsity of optimal solutions to obtain an $O(d)^{d^3}$-approximation for general matroids. A different line of work developed combinatorial algorithms based on matroid intersection~\cite{brown2022determinant,brown2022efficient}, achieving $d^{O(d)}$-approximations for arbitrary matroids. However, these local-exchange approaches appear to face a barrier at approximation factors of $d^{\Omega(d)}$.

The gap between these guarantees and the $e^{O(d)}$ estimation bounds was closed only recently. Sun and Vondrák \cite{sun2026determinant} and Bansal and Xu~\cite{bansal2026efficient} obtained $e^{O(d)}$-approximation algorithms for partition matroids. In work
concurrent with ours, Bansal, Li, Singh, and Xu~\cite{bansal2026iterative} gave a deterministic $e^{O(d)}$-approximation for general matroids using
iterative rounding, with a factor of about $e^{14d}$. They also remark that capacity inequalities, combined with the FPRAS of~\cite{chen2026fpras}, give a randomized $e^{2d+o(d)}$-approximation~\cite[Remark~1.4]{bansal2026iterative}.\footnote{The integrality gap bound (\cref{thm:main-estimate})
was obtained before~\cite{bansal2026iterative} appeared, and a manuscript
containing it was circulated privately in October 2026.}

\paragraph{Our contribution.} We show that the relaxation of~\cite{madan2020maximizing} has an integrality gap at most $e^{2d}$, with no lower-order term, and give a randomized polynomial-time algorithm that returns a basis whose determinant is within a factor $e^{2d+\varepsilon}$ of the relaxation value. Our main new ingredient is a structural property of near-optimal solutions, which we call \emph{$d$-coupling}. It links the two fractional variables in the relaxation: a point in the matroid base polytope and a point in the convex hull of independent sets of size $d$. This coupling allows us to combine two capacity inequalities for completely log-concave polynomials, applied basis-by-basis, to obtain the integrality-gap bound. To make the guarantee algorithmic, we reduce the rounding step to estimating coefficients of products of completely log-concave polynomials, which can be done efficiently using the FPRAS of~\cite{chen2026fpras}. Compared with~\cite{bansal2026iterative}, our algorithm is randomized rather than deterministic, but achieves a smaller constant in the exponent and admits a short modular analysis.
% TODO: motivation, prior work, comparison with previous approximation factors.
\subsection{Our results}
Our first result bounds the integrality gap of the convex relaxation of \cite{madan2020maximizing}, recalled in equations \eqref{eq:mnst} and \eqref{eq:cp} in \cref{sec:relaxation}. We write $\OPTCP$ to denote the optimal value of this convex relaxation.

\begin{theorem}[Integrality gap] \label{thm:main-estimate}
For vectors $v_1, \ldots, v_n \in \R^d$ and a matroid $\M$ with rank $r \geq d$,
\begin{equation*}
    e^{-2d} \cdot \OPTCP \leq \OPT \leq \OPTCP.
\end{equation*}
\end{theorem}

Our main result makes this bound algorithmic.
\begin{theorem}[Approximation algorithm]\label{thm:algorithm}
There is a randomized algorithm, \cref{alg:main}, that given rational vectors $v_1,\ldots,v_n\in\mathbb{Q}^d$, an independence oracle for a matroid $\M$ of rank $r\ge d$, and parameters $\varepsilon,\zeta\in(0,1]$, returns a basis $B$ of $\M$ satisfying
\begin{equation*}
    \det\left(\sum_{e \in B} v_e v_e^\top \right)\ \ge\ e^{-2d-\varepsilon}\,\mathrm{OPT}_{\mathrm{CP}}\ \ge\ e^{-2d-\varepsilon}\,\OPT
\end{equation*}
with probability at least $1-\zeta$. Its running time is polynomial in $n$, the bit length of the vectors, $1/\varepsilon$ and $\log(1/\zeta)$.
\end{theorem}

%%%%%%%%%%%%%%%%%%%%%%%%%%%%%%%%%%%%%%%%%%%%%%%%%%%%%%%%%%%%%%%%%%%%%%%%%%%%
\subsection{Technical Overview}
%%%%%%%%%%%%%%%%%%%%%%%%%%%%%%%%%%%%%%%%%%%%%%%%%%%%%%%%%%%%%%%%%%%%%%%%%%%%

Our approach consists of three main steps. We start from the convex relaxation introduced by Madan, Nikolov, Singh, and Tantipongpipat \cite{madan2020maximizing}. First, we approximately solve the relaxation to obtain a fractional solution with a large value. We then use complete log-concavity to construct a distribution on the bases of $\M$ whose expected determinant is comparable to the value of this solution. Finally, we apply the method of conditional expectations to round to a single basis with a comparable determinant.

We work with the following equivalent formulation of the relaxation, also established in \cite{madan2020maximizing}.
\begin{equation*}
    \log \OPTCP = \sup_{x\in P(\mathcal M)} \sup_{\alpha\in P(\mathcal M_d)} \inf_{z\in\mathbb R^E} \left\{\log\det\left(\sum_{e\in E}x_e e^{z_e}v_ev_e^\top\right) -\langle\alpha,z\rangle \right\}.  
\end{equation*}

The main new idea in our approach is to leverage a natural coupling between the two fractional variables in this relaxation: $x$, which belongs to the matroid base polytope, and $\alpha$, which belongs to the convex hull of independent sets of size $d$. A pair $(x,\alpha)$ is said to be ``$d$-coupled'' if $x_e=0$ implies $\alpha_e=0$, and
\begin{equation*}
    \sum_{e\in B}\frac{\alpha_e}{x_e}\le d \qquad\text{for every basis }B\in\mathcal B(\mathcal M).
\end{equation*}
An important consequence of $d$-coupling is that $\alpha\leq x$ coordinatewise (Lemma \ref{lem:coupled-prop}).
 
In fact, the optimal solutions of the relaxation satisfy this coupling; the challenge is to obtain it when working with an approximate solution. We achieve this through a rebalancing step: keeping $\alpha$ fixed, we replace $x$ by an optimizer of a weighted logarithmic objective, without decreasing the value of the relaxation. This coupling is the key structural property that allows us to convert a capacity bound for a determinantal polynomial into a lower bound on an expected determinant.

For $x\in P(\mathcal M)$, define the corresponding determinantal polynomial
\begin{equation*}
    p_x(w)=\det\left(\sum_{e\in E}x_e w_e v_ev_e^\top\right).
\end{equation*}
The inner infimum in the relaxation is precisely $\log\Cap_{\alpha}(p_x)$ (obtained by exchanging the $\log$ and $\inf$), where $\Cap_{\alpha}$ denotes the capacity with respect to $\alpha$. Thus, approximately solving the relaxation gives a pair $(x,\alpha)$ for which
\begin{equation*}
    \Cap_{\alpha}(p_x)\geq e^{-\varepsilon/3}\mathrm{OPT}_{\mathrm{CP}},
\end{equation*}
up to the approximation error in the optimization.

We next use complete log-concavity to turn this capacity bound into a lower bound on an expected determinant. Let $\nu$ be a completely log-concave distribution on the bases of $\M$ that is close, in KL divergence, to some distribution $\mu$ (also on bases) with marginals $x$. We show (in \cref{thm:main}) that
\begin{equation*}
    \mathbb E_{B\sim\nu}[F(B)]\geq e^{-2d-D_{\mathrm{KL}}(\mu\Vert\nu)} \operatorname{Cap}_{\alpha}(p_x).
\end{equation*}
The expected determinant can be written as a mixed derivative of a product of two completely log-concave polynomials. The first polynomial is obtained from the generating polynomial of $\nu$, while the second encodes the determinants of the $d$-subsets of the vectors. The capacities of the two polynomials are controlled by $\alpha$ and $x$, and this is where we use $d$-coupling. Indeed, for every basis $B$, the quantities $\alpha_e/x_e$, for $e\in B$, lie in $[0,1]$ and have sum at most $d$. This allows us to apply an entropy inequality for elementary symmetric polynomials, basis by basis. Combining the two capacity bounds, the terms involving $\alpha$ cancel, leaving a loss of at most $e^{2d}$, in addition to the factor arising from the KL divergence. In particular, taking $\nu=\mu$ gives the $e^{2d}$ bound on the integrality gap. For the algorithm, we instead use an external-field distribution, $\nu(B) \propto \lambda^B$ with $\lambda > 0$, fitted to the maximum-entropy distribution with marginals $x$.

Finally, we round $\nu$ to a single basis using the method of conditional expectations. The conditional expectations required at each step can again be expressed as coefficients of products of completely log-concave polynomials. Recent approximate-counting results \cite{chen2026fpras} allow us to estimate these coefficients efficiently, yielding an additional loss of at most $e^\varepsilon$.

\subsection{Organization}
\cref{sec:prelims} sets up notation and collects the required facts about completely log-concave and real-stable polynomials, maximum entropy distributions, and approximate counting. \cref{sec:relaxation} recalls the relaxation of \cite{madan2020maximizing}, introduces the
reformulation \eqref{eq:cp} and defines $d$-coupled pairs. \cref{sec:algorithm} presents the algorithm and an overview of its analysis. \cref{sec:estimation} proves the main estimate, \cref{thm:main}, and derives \cref{thm:main-estimate}. \cref{sec:params} shows how to compute the
parameters used by the algorithm, \cref{sec:rounding} shows how to round the resulting completely log-concave distribution
to a single basis, and \cref{sec:conclusion} proves \cref{thm:algorithm}.

%%%%%%%%%%%%%%%%%%%%%%%%%%%%%%%%%%%%%%%%%%%%%%%%%%%%%%%%%%%%%%%%%%%%%%%%%%%%
\section{Preliminaries}\label{sec:prelims}
%%%%%%%%%%%%%%%%%%%%%%%%%%%%%%%%%%%%%%%%%%%%%%%%%%%%%%%%%%%%%%%%%%%%%%%%%%%%

%%%%%%%%%%%%%%%%%%%%%%%%%%%%%%%%%%%%%%%%%%%%%%%%%%%%%%%%%%%%%%%%%%%%%%%%%%%%
\subsection{Notation}\label{sec:notation}
%%%%%%%%%%%%%%%%%%%%%%%%%%%%%%%%%%%%%%%%%%%%%%%%%%%%%%%%%%%%%%%%%%%%%%%%%%%%

Given matroid $\M = (E, \I)$ with $|E| = n$, we use $\mc{P}(\M)$ to denote the matroid base polytope of $\M$ and $\mc{B}(\M)$ to denote the set of bases of $\M$. For $s \in \mathbb{N}$, define $\I_s(\M) := \{ S \in \I: |S| = s\}$ as the set of all independent sets of size $s$ in $\M$ and $\M_s$ to denote the matroid with basis set $\I_s(\M)$. We will use $\OPT$ to denote the optimal value of the determinant maximization problem on $\M$. 

For vector $z \in \R^n$ and $S \subseteq E$, $z(S) := \sum_{i\in S} z_i$ and $z^S = \prod_{i \in S} z_i$. For vectors $x, y \in \R^n$, define $x^{y} = \prod_{i=1}^n x_i^{y_i}$. For a polynomial $p: \R^n \to \R$ and $\alpha \in \R^n$, the capacity of $p$ with respect to $\alpha$ is defined as 
\begin{equation*}
    \Cap_{\alpha}(p) = \inf_{x \in \R^n_{> 0}} \frac{p(x)}{x^{\alpha}}.
\end{equation*}
For $k \in \mathbb{N}$, $e_k(y) = \sum_{|S| = k} y^S$ is the $k$-th elementary symmetric polynomial. For $S \subseteq E$, $\partial^S = \prod_{e \in S} \partial_{y_e}$ and for $a \in \R^E_{\geq 0}$, $D_a = \sum_e a_e \partial_{y_e}$.

For $S \subseteq E$, let $V_S$ be the $d \times |S|$ matrix with columns $v_i$, $i \in S$, and let $F(S) := \det(V_S V_S^\top) = \det\left(\sum_{i \in S} v_i v_i^\top\right)$. For $x \in \R^n_{\geq 0}$, define
\begin{equation*}
    p_{x}(w) := \det\left(\sum_{i \in E} x_i w_i v_i v_i^\top \right) \qquad \text{and} \qquad p := p_{\one}.
\end{equation*}
By the Cauchy-Binet formula,
\begin{equation} \label{eq:cauchy-binet}
    p_{x}(w) = \sum_{S \subseteq E,\, |S| = d} x^S w^S \det(V_S V_S^\top).
\end{equation}

We use the conventions $0^0=1$, $0 \log 0 = 0$, $0/0 = 0$, and $c \log 0 = -\infty$ for $c > 0$.

%%%%%%%%%%%%%%%%%%%%%%%%%%%%%%%%%%%%%%%%%%%%%%%%%%%%%%%%%%%%%%%%%%%%%%%%%%%%
\subsection{Completely log-concave and real-stable polynomials}\label{sec:clc}
%%%%%%%%%%%%%%%%%%%%%%%%%%%%%%%%%%%%%%%%%%%%%%%%%%%%%%%%%%%%%%%%%%%%%%%%%%%%
A polynomial $g\in\R_{\ge0}[y_1,\dots,y_m]$ is \emph{log-concave} if $g\equiv0$ or $\log g$ is concave on $\R^m_{>0}$. It is \emph{completely log-concave} (CLC) if $D_{a_1}\cdots D_{a_k}g$ is log-concave for all $k\ge0$ and all $a_1,\dots,a_k\in\R^m_{\ge0}$, where $D_a=\sum_ia_i\partial_i$~\cite{anari2018log}. For homogeneous polynomials, complete log-concavity coincides with the Lorentzian property~\cite{branden2020lorentzian}. A polynomial is \emph{real stable} if it has real coefficients and does not vanish when every variable has positive imaginary part. We use the following standard facts.

\begin{fact} \label{fact:polys}
\begin{enumerate}[label=(\alph*)]
    \item\label{f:rs-clc} A homogeneous real-stable polynomial with nonnegative coefficients is CLC~\cite[Proposition~2.2 and Theorem~2.30]{branden2020lorentzian}.
    \item\label{f:prod} If $f$ and $g$ are completely log-concave polynomials in disjoint set of variables, then $fg$ is completely log-concave.
    \item\label{f:closure} Complete log-concavity is preserved by nonnegative directional derivatives, by setting variables to zero, and by positive rescaling of variables~\cite{anari2018log,branden2020lorentzian}.
    \item\label{f:bases} For every matroid $\M$ and every $\lambda\in\R^E_{>0}$, the polynomial $\sum_{B\in\mc{B}(\M)}\lambda^By^B$ is CLC~\cite{anari2018log,branden2020lorentzian}.
    \item\label{f:det} For positive semidefinite $A_1,\dots,A_n$, the polynomial $\det\left(\sum_iy_iA_i\right)$ is real-stable~\cite[Proposition~2.4]{borcea2008applications}.
    \item\label{f:inversion} If $f(z_1, \ldots, z_n)$ is a real-stable polynomial with degree $d_i$ for $z_i$, then the polynomial $z_i^{d_i} f(z_1, \ldots, z_{i-1}, -z_i^{-1}, z_{i+1}, \ldots, z_n)$ is also real-stable.~\cite[Lemma~1.7]{borcea2009lee}. Real stability is also preserved by partial derivatives and by setting a variable to a real value~\cite{borcea2009lee}.
\end{enumerate}
\end{fact}
The directional derivative $D_\one=\sum_e\partial_e$ preserves real stability: if $g(y)$ is real stable, so is $g(y+t\one)$ as a polynomial in $(y,t)$, hence so is $\partial_tg(y+t\one)$, and setting $t=0$ gives $D_\one g$.

\begin{corollary}\label{cor:complement}
For $x\in\R^E_{\ge0}$, the complemented determinantal polynomial
\begin{equation*}
    \tilde p_x(w)\coloneqq w^E\,p_x(w^{-1})=\sum_{|S|=d}x^S\det(V_S)^2\,w^{E\setminus S}
\end{equation*}
is homogeneous, real stable and has nonnegative coefficients. In particular it is CLC.
\end{corollary}

\begin{proof}
    By Fact \ref{fact:polys}\ref{f:det}, $p_x$ is real stable, and by~\eqref{eq:cauchy-binet} it is multiaffine. Applying Fact \ref{fact:polys}\ref{f:inversion} to each variable shows that $w^E p_x(-w^{-1})=(-1)^d\tilde p_x(w)$ is real stable, and multiplying by $(-1)^d$ preserves real stability. Complete log-concavity follows from Fact\ref{fact:polys}\ref{f:rs-clc}.
\end{proof}

The proof also uses the following property of completely log-concave distributions established in \cite{anari2018log}.
\begin{lemma}[{\cite[Lemma~5.8]{anari2018log}}] \label{lem:clc-existence}
Let $\M$ be a matroid on ground set $E$ and let $y$ be a point in $\mc{P}(\M)$. Then there is a distribution $\Tilde{\mu}$ supported on $\mc{B}(\M)$ with marginals $y$, i.e., $\operatorname{Pr}_{B \sim \Tilde{\mu}}[i \in B] = y_i$, such that $\Tilde{\mu}$ is completely log-concave.
\end{lemma}

We use two inequalities of Anari, Oveis Gharan and Vinzant.

\begin{theorem}[{\cite[Corollary~7.2]{anari2018log}}]\label{thm:aov}
Let $g\in\R_{\ge0}[y_1,\dots,y_n,w_1,\dots,w_n]$ be multiaffine and CLC, and let $\alpha\in[0,1]^n$. Then
\begin{equation*}
   \prod_{i=1}^n\left.\bigl(\partial_{y_i}+\partial_{w_i}\bigr)\,g(y, w) \right|_{y=w=0}\ \ge\ \left(\frac{\alpha}{e^2}\right)^{\alpha}\inf_{y,w\in\R^n_{>0}}\frac{g(y,w)}{y^\alpha\,w^{\one-\alpha}}. 
\end{equation*}
\end{theorem}

\begin{lemma}[{\cite[Lemma 2.14, Theorem 5.2]{anari2018log}}]\label{lem:hypersimplex}
    For a set $B$ and vectors $y \in \R^{|B|}_{> 0}$ and $z \in \R^{|B|}$ satisfying $0 \leq z_e \leq 1$ and $\sum_{e} z_e = d$,
    \begin{equation}
        e_d(y) \geq \prod_{e \in B} \left(\frac{y_e}{z_e} \right)^{z_e}.
    \end{equation}
\end{lemma}
\begin{proof}
    Observe that $e_d(y)$ is a completely log-concave polynomial in $y$. Any $z$ satisfying the conditions of the lemma lies in the Newton polytope of $e_d$. Therefore, by Lemma 2.14 of \cite{anari2018log}, there exists a completely log-concave polynomial $\Tilde{\mu}$ on the $d$-subsets of $B$ with marginals $z$ such that $\log \Cap_z(e_d) = \mc{H}(\Tilde{\mu})$, where $\mc{H}$ is the Shannon entropy.
    Since $\Tilde{\mu}$ is completely log-concave, Lemma 5.2 from \cite{anari2018log} gives $ \mc{H}(\Tilde{\mu}) \geq \sum_{e \in B} z_e \log \left(\frac{1}{z_e} \right)$. Combining these two inequalities gives
    \begin{equation*}
        \log \Cap_z(e_d)  \geq \sum_{e \in B} z_e \log \left(\frac{1}{z_e} \right).
    \end{equation*}
    Exponentiating and re-arranging completes the proof.
\end{proof}

\subsection{Maximum-entropy distributions and external fields}\label{sec:maxent}
% REORG: added one definitional sentence; Z, mu_theta, L_x were used in this subsection before being defined.
For $\theta \in \R^E$, let $Z(\theta) = \sum_{B \in \mc{B}(\M)} e^{\theta(B)}$, let $\mu_\theta(B) = e^{\theta(B)}/Z(\theta)$ be the corresponding external-field distribution on $\mc{B}(\M)$, and for $x \in \mc{P}(\M)$ let $L_{x}(\theta) = \log Z(\theta) - \langle \theta, x \rangle$. 

\begin{lemma}[\cite{singh2014entropy, straszak2019maximum}]\label{lem:maxent-duality}
For any $x \in \mc{P}(\M)$,
\begin{equation*}
    \inf_{\theta} L_{x}(\theta) = \max\{H(\nu): \nu \text{ is a distribution on } \mc{B}(\M) \text{ with marginals } x\}.
\end{equation*}
\end{lemma}
\begin{corollary}\label{cor:kl}
    For $x \in \mc{P}(\M)$, let $\mu^\star$ be the maximum entropy distribution with marginal $x$. For any $\theta \in \R^E$,
    \begin{equation*}
        \dkl\left(\mu^\star \Vert \mu_{\theta}\right) = L_{x}(\theta) - \inf_{\vartheta}L_{x}(\vartheta).
    \end{equation*}
\end{corollary}
\begin{proof} Expanding the KL divergence,
    \begin{align*}
        \dkl\left(\mu^\star \Vert \mu_{\theta}\right) &=  -H(\mu^\star) - \sum_B \mu^\star(B) \log \mu_{\theta}(B) = -H(\mu^\star) - \sum_B \mu^\star(B) \sum_{e\in B} \theta_e + \log Z(\theta)\\
        &= \log Z(\theta) -H(\mu^\star) -  \sum_{e\in E} \theta_e \sum_{B: e \in B} \mu^\star(B) =\log Z(\theta)-H(\mu^\star) - \langle \theta, x \rangle  \\
        &= L_{x}(\theta) - H(\mu^\star)
    \end{align*}
    By Lemma \ref{lem:maxent-duality}, $H(\mu^\star) = \inf_{\vartheta} L_{x}(\vartheta)$.
\end{proof}

%%%%%%%%%%%%%%%%%%%%%%%%%%%%%%%%%%%%%%%%%%%%%%%%%%%%%%%%%%%%%%%%%%%%%%%%%%%%
\subsection{Approximate counting}\label{sec:counting}
%%%%%%%%%%%%%%%%%%%%%%%%%%%%%%%%%%%%%%%%%%%%%%%%%%%%%%%%%%%%%%%%%%%%%%%%%%%%

For a weight function $\mu: 2^E \to \R_{\geq 0}$, the generating function of $\mu$ is defined as $g_{\mu}(y) = \sum_{S\subseteq E} \mu(S) y^S$ and its coefficient range is $R_{\mu} = \max_{S \in \mathrm{supp}(\mu)} \mu(S) / \min_{S \in \mathrm{supp}(\mu)} \mu(S)$.

\begin{theorem}[{\cite[Theorem~1.6]{chen2026fpras}}]\label{thm:coeff-counting}
Let $U$ be a finite set with $|U| = m$, and let $\mu, \nu: 2^U \to \R_{\geq 0}$ have completely log-concave generating polynomials. Suppose we are given value oracles for $\mu$
and $\nu$, sets $S_0, T_0$ with $\mu(S_0), \nu(T_0) > 0$, upper bounds on $R_{\mu}$ and $R_{\nu}$, and $\delta \in (0,1]$. Then there
is a randomized algorithm that, with probability at least $3/4$, estimates 
\begin{equation*}
    [y^{U}] \left(g_\mu(y) g_\nu(y) \right) = \sum_{S} \mu(S) \nu(U \setminus S)
\end{equation*}
within a factor $1 \pm \delta$, using $\Tilde{O}(m^{11}\left(m + \log (R_{\mu} R_{\nu}) \right)^2 \delta^{-2}$  arithmetic operations and oracle calls.
\end{theorem}

%%%%%%%%%%%%%%%%%%%%%%%%%%%%%%%%%%%%%%%%%%%%%%%%%%%%%%%%%%%%%%%%%%%%%%%%%%%%
\section{The Relaxation}\label{sec:relaxation}
%%%%%%%%%%%%%%%%%%%%%%%%%%%%%%%%%%%%%%%%%%%%%%%%%%%%%%%%%%%%%%%%%%%%%%%%%%%%
\paragraph{The MNST relaxation} Madan, Nikolov, Singh, and Tantipongpipat \cite{madan2020maximizing} introduced the following relaxation for the problem. 
\begin{equation}
    \sup_{x \in \mc{P}(\M)} \inf_{z \in \mc{Z}} \; \log \det\left(\sum_{i \in E} x_i e^{z_i} v_i v_i^\top \right) = \sup_{x \in \mc{P}(\M)} \inf_{z \in \mc{Z}} \; \log p_x(e^z)  \tag{MNST} \label{eq:mnst}
\end{equation}
where $\mc{Z} = \{\z \in \R^n: z(S) \geq 0 \quad \forall S \in \I_d(\M) \}$.

They also established that the above program is equivalent to the following program
\begin{equation}
    \sup_{x \in \mc{P}(\M)} \sup_{\alpha \in \mc{P}(\M_d)} \inf_{z} \; \log p_x(e^z) - \langle \alpha, z\rangle.  \label{eq:cp} \tag{CP}
\end{equation}
This is the main relaxation we will work with. Lemma \ref{lem:cp-upper} establishes that the above program is indeed a relaxation.  Since \eqref{eq:cp} is in log-scale, we write $\log \OPTCP$ to denote its optimal value. For fixed $z$ the objective is jointly concave in $(x, \alpha)$, so the objective of \eqref{eq:cp} is a concave function of $(x, \alpha)$ (see the proof of Lemma \ref{lem:attainment}).

We will assume that there exists an $S \in \mc{I}_d$ with $\det(V_S) \neq 0$. Otherwise, every basis has determinant $0$. Deciding the existence of this set can be solved by matroid intersection between $\M_d$ and the linear independence matroid on $V$.

Since $\log$ is increasing and continuous on $[0, \infty)$ (with $\log 0 = -\infty$), we can exchange the $\log$ and $\inf$, thus getting
\begin{align}
   \log \OPTCP &=  \sup_{x \in \mc{P}(\M)} \sup_{\alpha \in \mc{P}(\M_d)}  \log\left[ \inf_z \frac{p_x(e^z)}{e^{\langle \alpha, z \rangle}} \right] \notag\\ 
   &=  \sup_{x \in \mc{P}(\M)} \sup_{\alpha \in \mc{P}(\M_d)}  \log \Cap_{\alpha}(p_x).  \tag{CP-0}\label{eq:cp-1}  
\end{align}

We will consider one more reformulation of the above program that separates $x$ and $\alpha$ using the rescaling $e^{z_i} \to x_i e^{z_i}$. 
\begin{lemma} \label{lem:rescaling}
    For any $\alpha \in \mc{P}(\M_d)$ and $x \in \R^E_{\geq 0}$,
    \begin{equation*}
       \log \Cap_{\alpha}(p_x) = \log \Cap_{\alpha}(p) + \langle \alpha, \log x \rangle.
    \end{equation*}
\end{lemma}
\begin{proof}
Let $S=\operatorname{supp}(x)$, and note that $p_x(e^u)$ does not depend on $u_e$ for $e\notin S$. If $\alpha_e>0$ for some $e\notin S$, then $\langle\alpha,\log x\rangle=-\infty$, so the right side is $-\infty$. On the left, letting $u_e\to\infty$ in $\log p_x(e^u)-\langle\alpha,u\rangle$ shows that $\log\Cap_\alpha(p_x)=-\infty$.

So, we can assume that $\alpha_e=0$ for all $e\notin S$. Let $p_S$ denote the polynomial obtained by restricting to variables in $S$. For $e\in S$ we substitute $w_e=u_e+\log x_e$, so that $x_e e^{u_e}=e^{w_e}$. This gives
\begin{equation*}
    \log\Cap_\alpha(p_x) =\inf_{u\in\R^E}\ \log p_x(e^u)-\langle\alpha,u\rangle =\inf_{w_S\in\R^S}\ \log p_S(e^{w_S})-\langle\alpha_S,w_S\rangle\;+\;\langle\alpha,\log x\rangle .
\end{equation*}
It remains to show that the infimum on the right equals $\log\Cap_\alpha(p)$. For every $w\in\R^E$ we have $\langle\alpha,w\rangle=\langle\alpha_S,w_S\rangle$, and $p(e^w)\ge p_S(e^{w_S})$ because $p$ has nonnegative coefficients. So $\log \Cap_\alpha(p) \geq \log p_S(e^{w_S})-\langle\alpha_S,w_S\rangle$. Conversely, $p(e^w)\to p_T(e^{w_S})$ as $w_e\to-\infty$ for all $e\notin S$, so $\log\Cap_\alpha(p)\le\log p_S(e^{w_S})-\langle\alpha_S,w_S\rangle$ for every $w_S$.
\end{proof}

Taking the supremum over $x$ and $\alpha$ in \eqref{eq:cp-1} and applying Lemma \ref{lem:rescaling}, we get
\begin{equation}
    \OPTCP = \sup_{\alpha \in \mc{P}(\M_d)} \Cap_{\alpha}(p) \cdot \sup_{x \in \mc{P}(\M)} x^{\alpha}. \label{eq:sep}
\end{equation}

\begin{lemma}\label{lem:cp-upper}
    The program \eqref{eq:cp} satisfies $\OPTCP \geq \OPT$.
\end{lemma}
\begin{proof}
    If $\OPT = 0$, there is nothing to prove. So, let $B$ be any basis of the matroid with $F(B) > 0$. For each $S \subseteq B$, $|S| = d$, define $\pi(S) = F(S) / F(B) $ and $\alpha = \sum_{S \subseteq B, |S| = d} \pi(S) \cdot \mathbf{1}_S$ and $x = \vc{1}_B$. Then $x \in \mc{P}(\M)$ and $\alpha \in \mc{P}(\M_d)$. By the Cauchy-Binet inequality, we have
    \begin{align*}
        p_x(y) &= \det\left(\sum_{i \in B} y_i v_i v_i^\top\right) = \sum_{S \subseteq B, |S| = d} y^S F(S) =F(B) \cdot \sum_{S \subseteq B, |S| = d} y^S \pi(S) \\
        &\geq F(B)  \prod_{i \in B} y_i^{\alpha_i} \tag{Using AM-GM inequality} \\
        &= F(B) \cdot y^\alpha.
    \end{align*}
    The last equation uses the fact that $\alpha_e = 0$ for all $e \notin B$. Therefore, $\log\OPTCP \geq \log \Cap_\alpha(p_x) \geq \log F(B)$ for any $B$. 
\end{proof}

%%%%%%%%%%%%%%%%%%%%%%%%%%%%%%%%%%%%%%%%%%%%%%%%%%%%%%%%%%%%%%%%%%%%%%%%%%%%
\subsection{$d$-coupled pairs}
%%%%%%%%%%%%%%%%%%%%%%%%%%%%%%%%%%%%%%%%%%%%%%%%%%%%%%%%%%%%%%%%%%%%%%%%%%%%
\begin{definition}[$d$-coupled]
   The pair $(x, \alpha) \in \mc{P}(\M) \times \mc{P}(\M_d)$ is said to be $d$-coupled if
   \begin{itemize}
       \item If $x_e = 0$, then $\alpha_e = 0$,
       \item $\langle \frac{\alpha}{x}, \mathbb{1}_B \rangle \leq d$ (with $0/0=0$) for all $B \in \mc{B}(\M)$.
   \end{itemize}
\end{definition}
\begin{lemma} \label{lem:coupled-prop}
    For a $d$-coupled pair $(x, \alpha) \in \mc{P}(\M) \times \mc{P}(\M_d)$, let $\beta_e = \alpha_e / x_e$ with $0/0 = 0$. Then $\beta_e \leq 1$ for all $e \in E$ and $\sum_e \beta_e x_e = d$.
\end{lemma}
\begin{proof}
    Since $\alpha_e = 0$ whenever $x_e = 0$, $\beta$ is well-defined. 
    Since $\alpha \in \mc{P}(\M_d)$, we get
    \begin{equation*}
        \sum_e  \beta_e x_e = \sum_e \alpha_e = d. 
    \end{equation*}
    From the definition of $d$-coupled, we have $\langle \beta, \one_B \rangle \leq d = \langle \beta, x\rangle$ for all $B \in \mc{B}(\M)$. So $x$ is the maximizer of $\langle \beta, y \rangle$ for all $y \in \mc{P}(\M)$. 
    
    Let $c_1 > c_2 \ldots > c_k > 0$ be the distinct values of $\beta$, and set $c_{k+1} = 0$. Let $E_i := \{ e \in E: \beta_{e} \geq c_i\}$ be the level sets of $\beta$. Then for any $y \in \mc{P}(\M)$,
    \begin{equation*}
        \sum_{e \in E} \beta_e y_e = \sum_{i=1}^k (c_{i} - c_{i+1}) \cdot y(E_i) \leq \sum_{i=1}^k (c_{i} - c_{i+1}) r_{\M}(E_i).
    \end{equation*}
    Note that the RHS is the optimal value of the max-weight greedy algorithm on $\M$ with weight $\beta$, so any optimizer must be tight on all level sets. Therefore, $x(E_i) = r_{\M}(E_i)$ for all $i \in [k]$.

    For an $e \in E$ with $\beta_e > 0$ (therefore $x_e, \alpha_e > 0$), let $E_i$ be the smallest level set containing $e$, i.e., $beta_e = c_i$. Then $r_{\M}(E_i) \geq r_{\M}(\{e\}) > 0$. So we have
    \begin{equation*}
        c_i \cdot r_{\M}(E_i) =c_i \cdot x(E_i) \leq \sum_{e \in E_i} \beta_e x_{e} = \sum_{e \in E_i} \alpha_e \leq r_{\M_d}(E_i) \leq r_{\M}(E_i).
    \end{equation*}
    Here, the last inequality follows from $\alpha \in \mc{P}(\M_d)$. Therefore, $\beta_e \leq 1$ for all $e \in E$.
\end{proof}

%%%%%%%%%%%%%%%%%%%%%%%%%%%%%%%%%%%%%%%%%%%%%%%%%%%%%%%%%%%%%%%%%%%%%%%%%%%%
\section{The Algorithm and Overview}\label{sec:algorithm}
%%%%%%%%%%%%%%%%%%%%%%%%%%%%%%%%%%%%%%%%%%%%%%%%%%%%%%%%%%%%%%%%%%%%%%%%%%%%
\Cref{alg:main} summarizes the algorithm. Each step points to the result where it is analyzed.

\begin{algorithm}[ht]
\caption{Determinant maximization under a matroid constraint}\label{alg:main}
\textbf{Input:} rational vectors $v_1,\ldots,v_n\in\mathbb{Q}^d$; independence oracle for $\M$ (rank $r\geq d$); $\varepsilon,\zeta\in(0,1]$.\\
\textbf{Output:} a basis $B$ with $F(B)\ge e^{-2d-\varepsilon}\cdot \OPTCP$ with probability at least $1-\zeta$.
\begin{algorithmic}[1]
\LState{If no independent $d$-set of $\M$ has $\det V_S\neq0$ (decided by matroid intersection), \Return any basis.}
\LState{\textbf{Relaxation.} Compute rational $(x_0, \ba) \in \mc{P}(\M) \times \mc{P}(\M_d)$ with $ \Cap_{\ba}(p_{x_0}) \geq e^{-\varepsilon/3}\OPTCP. $ \hfill(Lemma \ref{lem:solve-cp})} 
\LState{\textbf{Rebalance.} Compute $\bx \in\argmax_{y\in\mc{P}(\M)}\sum_e\ba_e\log y_e$ exactly. \hfill(Lemma \ref{lem:rebalance})}
\LState{\textbf{Fit fields.} Let $\mu^\star$ be the maximum entropy distribution on $\mc{B}(\M)$ with marginals $\bx$. Compute rational $\lambda\in\mathbb{Q}^E_{>0}$ whose external-field law $\nu(B)\propto\lambda^B$ satisfies $\dkl(\mu^\star \Vert \nu) \leq \varepsilon/3$. \hfill(Lemma \ref{lem:fit-fields})}
\LState{\textbf{Round.} $C,O\gets\emptyset$. Define $\rho(C, O) = \mathbb{E}_{\nu}\left[ F(B) \,| \, C \subseteq B, B \cap O = \emptyset \right]$}
\Indent
\For{$e=1,\dots,n$} \hfill(\cref{thm:rounding})
    \LState{Estimate $\rho(C+e,O)$ and $\rho(C,O+e)$ to relative accuracy $1\pm\varepsilon/(24n)$, each with failure probability $\zeta/(8n)$, via Lemma \ref{lem:cond-sums}.}
    \LState{Move $e$ into $C$ or $O$ according to the larger estimate (feasible branches only).} 
    \EndFor
\EndIndent
\State \Return $B=C$.
\end{algorithmic}
\end{algorithm}

The four main parts of the analysis can be described as follows.

\paragraph{Relaxation (Step 2)} Using Lemma \ref{lem:solve-cp}, we compute $(x_0, \ba) \in \mc{P}(\M) \times \mc{P}(M_d)$ such that $\Cap_{\ba}(p_{x_0}) \geq e^{-\varepsilon/3} \cdot \OPTCP$. Since the pair $(x_0, \alpha)$ is an approximate maximizer, we cannot guarantee that the pair is $d$-coupled. The next step obtains a $d$-coupled pair without reducing the capacity.

\paragraph{Rebalancing (Step 3)} By Lemma \ref{lem:rescaling}, $\log \Cap_{\ba}(p_x) = \log\Cap_{\ba}(p) + \langle \ba, \log x \rangle$.  So replacing $x_0$ with a maximizer $\bx$ of $\langle \ba, \log x \rangle$ over $\mc{P}(\M)$ does not decrease the capacity, and by Lemma \ref{lem:rebalance}, the new pair $(\bx, \ba)$ is $d$-coupled. We can now use this pair to obtain a completely log-concave distribution with a good expected value.

\paragraph{Estimation (Step 4)} Let $\mu^\star$ be the maximum entropy distribution on $\mc{B}(\M)$ with marginals $\bx$. Let $\nu(B) \propto \lambda^B$ be the external field distribution fitted to $\mu^\star$ by Lemma \ref{lem:fit-fields} such that $\dkl(\mu^\star \Vert \nu) \leq \varepsilon/3$. \cref{thm:main} shows that 
\begin{equation*}
    \mathbb{E}_{B \sim \nu} F(B) \geq e^{-2d - \varepsilon/3} \cdot \Cap_{\ba}(p) \cdot {\bx}^{\ba} \geq e^{-2d - 2\eps/3} \cdot \OPTCP.
\end{equation*}

\paragraph{Rounding (Step 5)} Finally, we round $\nu$ to a single basis by the method of conditional expectations. The conditional expectations reduce to coefficients of products of completely log-concave polynomials, which the approximate counting algorithm of \cite{chen2026fpras} estimates efficiently (Lemma \ref{lem:cond-sums}). By Theorem 7.3, we obtain a basis $B$ with $F(B) \geq e^{-2d-\varepsilon} \cdot \OPTCP$. 
%%%%%%%%%%%%%%%%%%%%%%%%%%%%%%%%%%%%%%%%%%%%%%%%%%%%%%%%%%%%%%%%%%%%%%%%%%%%
\section{Estimation Using Completely Log-Concave Polynomials}\label{sec:estimation}
%%%%%%%%%%%%%%%%%%%%%%%%%%%%%%%%%%%%%%%%%%%%%%%%%%%%%%%%%%%%%%%%%%%%%%%%%%%%
% REORG: old title was "Estimation using " (unfinished).
Throughout this section, let $(x, \alpha) \in \mc{P}(\M) \times \mc{P}(\M_d)$ be a $d$-coupled pair and $\beta_e = \alpha_e / x_e$ (with $0/0 = 0$). Let $\mu^\star$
be any distribution on $\mc{B}(\M)$ with marginals $x$, and let $\nu$ be
any distribution on $\mc{B}(\M)$ whose generating polynomial $g_{\nu}(y) = \sum_{B \in \mc{B}(\M)} \nu(B) y^B$
is completely log-concave.The main result of this section is the following.

\begin{theorem} \label{thm:main}
Let $(x, \alpha)$ be a $d$-coupled pair and let $\mu^\star$ be a distribution on $\mc{B}(\M)$ with marginals $x$. For any completely log-concave distribution $\nu$ on $\mc{B}(\M)$, the following inequality holds true:
\begin{equation*}
     \sum_{B \in \mc{B}(\M)} \nu(B) F(B) \geq e^{-2d} \cdot e^{-\dkl(\mu^\star \Vert \nu)} \cdot \Cap_{\alpha}(p) \cdot x^{\alpha}.
\end{equation*}
\end{theorem}

We will derive the expectation as derivative of the product of two completely log-concave polynomials $q$ and $p^{\vee}$, defined as follows.
\begin{equation*}
    q(y) = \sum_{B \in \mc{B}(\M)} \nu(B) \sum_{\substack{S \subseteq B \\ |S| = d}} y^S \qquad \text{and} \qquad p^{\vee}(y) = \sum_{\substack{S\subseteq E \\ |S| = d}} w^{E \setminus S} \, F(S).
\end{equation*}

Note that $q$ is completely log-concave via Fact \ref{fact:polys}\ref{f:closure} as
\begin{equation*}
    q(y) = \frac{1}{(r-d)!}\left(\sum_{e\in E} \partial_e \right)^{r-d} g_{\nu}(y).
\end{equation*}

$p^{\vee}$ is also completely log-concave as it is obtained by inversion from $p$ as $p^{\vee}(w) = (-1)^d w^E p(-w^{-1})$.

By Fact \ref{fact:polys}\ref{f:prod}, the product of $p^{\vee}$ and $q$ is also completely log-concave. The following lemma relates their product to the sampling distribution.
\begin{lemma} \label{lem:poly}
Define the polynomial $g(y, w) := q(y) \cdot p^{\vee}(w)$. Then $g$ is completely log-concave multiaffine polynomial that satisfies
    \begin{equation*}
        \prod_{i=1}^n \left((\partial_{y_i} + \partial_{w_i})\right) g(y, w) \; \Big|_{y=w=0} = \sum_{B \in \mc{B}(\M)} \nu(B) F(B).
    \end{equation*}
\end{lemma}
\begin{proof}
    $g$ is completely log-concave by Fact \ref{fact:polys}\ref{f:prod} and it is multiaffine because $q$ and $p^\vee$ are multiaffine in disjoint variables.
    Exanding 
    \begin{equation*}
        g(y, w) = \sum_{B \in \mc{B}(\M)} \nu(B) \sum_{\substack{S' \subseteq B \\ |S'| = d}} \sum_{\substack{S \subseteq E \\ |S| = d}} F(S) y^{S'}w^{E\setminus S} 
    \end{equation*}
    $\prod_i (\partial_{y_i} + \partial_{w_i}) y^{S'}w^{E\setminus S} \vert_{y=w=0} \neq 0$ if and only if $S' \cup \{E \setminus S\} = E$ or equivalently, $S = S'$.
\end{proof}
\begin{lemma} \label{lem:q}
The polynomial $q$ satisfies
\begin{equation*}
    \Cap_{\alpha}(q) \geq \alpha^{-\alpha} \cdot e^{-\dkl(\mu^\star \Vert \nu)} \cdot x^{\alpha}.
\end{equation*}

\end{lemma}
\begin{proof}
Fix $y \in \R^E_{>0}$ and define $f(B) := \sum_{S \subseteq B, |S| = d} y^S $. Then
\begin{align}
    \log q(y) = 
     \log \mathbb{E}_{\nu} f &\geq \log \mathbb{E}_{\mu^\star} f \cdot \frac{\nu}{\mu^\star} \tag{dropping $B \notin \operatorname{supp}(\mu^\star)$}\\
    &\geq \mathbb{E}_{\mu^\star} \log f + \mathbb{E}_{\mu^\star} \log \frac{\nu}{\mu^\star} \tag{by Jensen's inequality} \\
    &= \mathbb{E}_{\mu^\star} \log f - \dkl(\mu^\star \Vert \nu) \label{eq:kl}
\end{align}

We claim that for any basis $B$ with $\mu^\star(B) > 0$, we have $\sum_{e \in B} \beta_e = d$. This is because $\mathbb{E}_{\mu^\star} \langle \beta, 1_B\rangle = \sum_{e} \beta_e x_e = d$. As $\sum_{e \in B} \beta_e \leq d$ for all $B \in \mc{B}(\M)$, the equality must hold for any $B$ in support of $\mu^\star$.

Define $U = \operatorname{supp}(\alpha)$. Then $\beta_e > 0$ if and only if $e \in U$. Then for any basis $B$,
    \begin{align*}
      f(B)&=  e_d\left( \left\{ y_e : e \in B \right\}\right) \geq e_d\left( \left\{ y_e : e \in B \cap U \right\}\right).
    \end{align*}

    Since the marginals of $\mu^\star$ are $x$, we have $d \leq \mathbb{E}_{B \sim \operatorname{supp}(\mu^\star)} \langle \beta, \one_B \rangle = \langle \beta, x\rangle = d$
    where the last equation follows from Lemma \ref{lem:coupled-prop}.
    So for any $B \in \operatorname{supp}(\mu^\star)$, 
    we have $\sum_{e \in B} {\beta}_e = d$. Since $\beta$ is only supported on $U$, we have $\sum_{e \in B \cap U} {\beta}_e = d$.
  Moreover ${\beta}_e \leq 1$ for all $e \in U$. 
  
  Therefore, using Lemma \ref{lem:hypersimplex}, we have
    \begin{align}
      f(B) &\geq e_d\left( \left\{ y_e : e \in B \cap U \right\}\right) \geq \prod_{e \in B \cap U} \left(\frac{y_e}{{\beta}_e} \right)^{{\beta}_e} = \prod_{e \in B \cap U} \left(\frac{y_e x_e}{{\alpha}_e}\right)^{{\beta}_e} = \exp\left(\sum_{e\in B \cap U}{\beta}_e\log\left(\frac{y_e x_e}{{\alpha}_e}\right)\right). \label{eq:one-term}
    \end{align}
    Combining equations \eqref{eq:kl} and \eqref{eq:one-term}, for any $y \in \R^{|E|}_{>0}$,
    \begin{align*}
        q(y) &\geq  \exp\left(\sum_B \mu^\star(B) \sum_{e\in B \cap U}{\beta}_e \log\left(\frac{y_e x_e}{{\alpha}_e}\right)- \dkl(\mu^\star \Vert \nu)\right) \\
        &= \exp\left(\sum_{e \in U} {\beta}_e x_e \log\left(\frac{y_e x_e}{\alpha_e}\right)- \dkl(\mu^\star \Vert \nu)\right) \\
        &= \exp\left(\sum_{e \in U} \alpha_e \log\left(\frac{y_e x_e}{\alpha_e}\right)- 
        \dkl(\mu^\star \Vert \nu)\right) = y^{\alpha} \cdot \frac{x^{\alpha}}{\alpha^{\alpha}} \cdot e^{- \dkl(\mu^\star \Vert \nu)} .
    \end{align*}
    Dividing by $y^{\alpha}$ and taking infimum over $y$ completes the proof.
\end{proof}

\begin{lemma}\label{lem:p}
   $p^{\vee}$ satisfies $
        \inf_{w \in \R^n_{>0}} \frac{p^{\vee}(w)}{w^{1-\alpha}} = \operatorname{Cap}_{\alpha}(p)$. 
\end{lemma}
\begin{proof}
    For any $w \in \R^n_{> 0}$, let $u = w^{-1} \in  \R^n_{> 0}$. Then, using $w > 0$, 
    \begin{align*}
        \frac{p^{\vee}(w)}{w^{1-{\alpha}}} &= \frac{\sum_{S \subseteq E, |S| = d} w^{E\setminus S} F(S)}{w^{1-\alpha}} = \frac{\sum_{S \subseteq E, |S| = d}  (w^S)^{-1} F(S)}{w^{-\alpha}} \\
        &= \frac{\sum_{S \subseteq E, |S| = d}  u^{ S} F(S)}{u^{\alpha}} =  \frac{p(u)}{u^{\alpha}}.
    \end{align*}
    Taking infimum completes the proof.
\end{proof}

\begin{proof}[of Theorem \ref{thm:main}]
    By Lemma \ref{lem:poly}, 
    \begin{equation*}
        \prod_{i=1}^n (\partial_{y_i} + \partial_{w_i}) g(y, w) \;\Big|_{y=w=0} = \sum_{B} \nu(B) F(B)\;.
    \end{equation*}
    Since $g$ is completely log-concave and ${\alpha} \in [0,1]^n$, Theorem \ref{thm:aov} gives
    \begin{equation}
        \prod_{i=1}^n (\partial_{y_i} + \partial_{w_i}) g(y, w)\; \Big|_{y=w=0} \geq \left(\frac{{\alpha}}{e^2} \right)^{{\alpha}} \cdot \inf_{y, w \in \R_{>0}^n} \frac{g(y, w)}{y^{{\alpha}} w^{1-{\alpha}}}. \label{eq:ineq}
    \end{equation}
    Expanding $g$ and separating factors in $q$ and $p^\vee$ gives:
    \begin{align*}
        \inf_{y, w \in \R_{>0}^n} \frac{g(y, w)}{y^{{\alpha}} w^{1-{\alpha}}} &= \inf_{y, w \in \R_{>0}^n} \frac{q(y) p^{\vee}(w)}{y^{{\alpha}} w^{1-{\alpha}}} =  \inf_{y\in \R_{>0}^n} \frac{q(y)}{y^{{\alpha}} } \cdot  \inf_{w \in \R_{>0}^n} \frac{p^{\vee}(w)}{w^{1-{\alpha}}}.
    \end{align*}
    Using Lemma \ref{lem:q} and Lemma \ref{lem:p}, we get 
    \begin{align}
        \inf_{y, w \in \R_{>0}^n} \frac{g(y, w)}{y^{{\alpha}} w^{1-{\alpha}}} &
        \geq {\alpha}^{-\alpha} \cdot \Cap_{\alpha}(p) \cdot x^{\alpha} \cdot e^{-\dkl(\mu^\star \Vert \nu)}.\label{eq:together}
    \end{align}
    Combining equations \eqref{eq:ineq} and \eqref{eq:together} gives
    \begin{align*}
        \prod_{i=1}^n (\partial_{y_i} + \partial_{w_i}) g(y, w)\; \Big|_{y=w=0} &\geq \left(\frac{{\alpha}}{e^2} \right)^{{\alpha}} \cdot {\alpha}^{-{\alpha}} \cdot e^{-\dkl(\mu^\star \Vert \nu)} \cdot \Cap_{\alpha}(p) \cdot x^{\alpha}\\
        &= e^{-2\sum_{i\in E} {\alpha}_i} \cdot e^{-\dkl(\mu^\star \Vert \nu)} \cdot \Cap_{\alpha}(p) \cdot x^{\alpha} \\
        &= e^{-2d} \cdot e^{-\dkl(\mu^\star \Vert \nu)} \cdot \Cap_{\alpha}(p) \cdot x^{\alpha}.
    \end{align*}
    Here the last equality uses $\sum_i \alpha_i = d$ as $\alpha \in \mc{P}(\M_d)$.
\end{proof}

\begin{proof}[of \cref{thm:main-estimate}]
    Lemma \ref{lem:cp-upper} gives $\OPT \leq \OPTCP$. By Lemma \ref{lem:attainment}, there exist $(x_0, \alpha) \in \mc{P}(\M)$ with $\Cap_{\alpha}(p_{x_0}) = \OPTCP$. Let $x = \argmax_{y \in \mc{P}(\M)} \langle \alpha, \log y \rangle$. Then by Lemma \ref{lem:rebalance}, the pair $(x, \alpha)$ is $d$-coupled and by Lemma \ref{lem:rescaling}, 
    \begin{equation*}
        \OPTCP = \Cap_{\alpha}(p_{x_0}) = \Cap_{\alpha}(p) \cdot x^{\alpha}.
    \end{equation*}
    Let $\Tilde{\mu}$ denote the completely log-concave distribution on $\mc{B}(\M)$ with marginals $x$ guaranteed by Lemma \ref{lem:clc-existence}. Then applying \cref{thm:main} with $\nu = \mu^\star = \Tilde{\mu}$, we get 
    \begin{equation*}
        \sum_{B \in \mc{B}(\M)} \Tilde{\mu}(B) F(B) \geq e^{-2d} \cdot \Cap_{\alpha}(p) \cdot x^{\alpha} = e^{-2d} \cdot \OPTCP.
    \end{equation*}
    Thus there exists a $B \in \mc{B}(\M)$ with $F(B) \geq e^{-2d} \cdot \OPTCP$.
\end{proof}

%%%%%%%%%%%%%%%%%%%%%%%%%%%%%%%%%%%%%%%%%%%%%%%%%%%%%%%%%%%%%%%%%%%%%%%%%%%%
\section{Computing the Parameters}\label{sec:params}
%%%%%%%%%%%%%%%%%%%%%%%%%%%%%%%%%%%%%%%%%%%%%%%%%%%%%%%%%%%%%%%%%%%%%%%%%%%%

\subsection{Solving the relaxation}
\begin{lemma}[Attainment]\label{lem:attainment}
    The supremum in \eqref{eq:cp} is attained.
\end{lemma}
\begin{proof}
    Define $\Psi(x, \alpha) := \inf_z \; \log p( x \cdot e^z) - \langle \alpha, z \rangle $. Then 
    \begin{equation*}
        \log \OPTCP = \sup_{x, \alpha \in \mc{P}(\M) \times \mc{P}(\M_d)} \Psi(x, \alpha).
    \end{equation*}
    As  $\mc{P}(\M) \times \mc{P}(\M_d)$ is compact, it suffices to show that $\Psi$ is concave and upper semi-continuous on $\R^E_{\geq 0} \times \R^E$.
    For a fixed $z$, $(x, \alpha) \to \log p(x \cdot e^z) - \langle \alpha, z\rangle$ is jointly concave in $x, \alpha$ as it is the sum of two concave functions.  It is also continuous with values in  $[-\infty, \infty)$. So $\Psi$ is the pointwise infimum of these maps over $z$, so it is concave and upper semicontinuous, and the supremum is attained on the compact set $\mc{P}(\M) \times \mc{P}(\M_d)$.
\end{proof}

\begin{lemma}[Solving the relaxation]\label{lem:solve-cp}
For $\sigma > 0$, one can compute rational $(x_0, \alpha) \in \mc{P}(\M) \times \mc{P}(\M_d)$ satisfying 
\begin{equation*}
    \mathrm{Cap}_{\alpha}(p_{x_0})  \geq e^{-\sigma} \cdot \OPTCP
\end{equation*}
in time polynomial in the input length and $1/\sigma$.
\end{lemma}
\begin{proof} 
    Let $\mc{L}_V$ be the linear independence matroid for vectors in $V$. For $x \geq 0$, $\Cap_{\alpha}(p_x) = 0$ if $\alpha$ is not in the Newton polytope of $\mc{P}(\mc{L}_{V})$. So, we can restrict $\alpha$ to be in the matroid intersection polytope $Q = \mc{P}(\M_d) \cap \mc{P}(\mc{L}_{V})$. Restricting to $Q$ does not change the objective.

    By Lemma \ref{lem:attainment}, 
    \begin{equation*}
        \log \OPTCP = \max_{x, \alpha \in \mc{P}(\M) \times Q} \Psi(x, \alpha)
    \end{equation*}
    where $\Psi$ is jointly concave.

    We approximately maximize $\Phi$ using the ellipsoid method. First, we restrict $\mc{P}(\M)$ to bound the range of the objective. Without loss of generality, we assume that $\M$ has no loops as removing loops does not affect the relaxation or $\OPT$. For each element $e$, pick a basis $B_e$ containing $e$, and define $\Hat{x} = \frac{1}{n} \sum_{e \in E} \one_{B_e}$. Then $\Hat{x}_e \geq 1/n$ for each $e \in E$. Let $s = \sigma / 8n$ and define $X_s = \{ x \in \mc{P}(\M): x_e \geq s/n \; \forall e \in E\}$. For any $x \in \mc{P}(\M)$, define $x' = (1-s) x + s \Hat{x}$. Then $x' \in X_s$ and $p_{x'} \geq (1-s)^d p_{x}$ coefficient-wise, so restricting to $X_s$ decrease the maximum by at most $ d \log(1-s) \leq 2ds \leq \sigma/4$ (using $s \leq 1/2$ and $d \leq n$). The non-zero coefficients of $p$ have logarithms bounded by $\log\det(V_S)^2$ over linear independent $d$-subsets $S$, and this is polynomial in the bit length of $V$.

    For rational $\alpha\in Q$, we can approximate $\Psi(x, \alpha)$ to arbitrary inverse-polynomial additive accuracy in polynomial time. Indeed, the capacity term, $\log \Cap_{\alpha}(p_x)$ is approximated to within an additive factor of $\rho$ using \cite[Theorem~8.1]{straszak2019maximum}: the polynomial $p$ has a determinant evaluation oracle, its support is the set of bases of $L_V$, and the logarithms of its nonzero coefficients are polynomially bounded.
    
    A concave function given by an approximate evaluation oracle can be maximized to additive accuracy $\rho$ over a polytope given by a separation oracle in polynomial time \cite[Theorem 4.3.13]{grotchel1988geometric}\footnote{We ignore details about dimension of $Q$ and $\mc{P}(\M)$. Standard convex programming techniques can be used here.}. The polytopes $X_s$ and $Q$ have separation oracles via matroid rank functions. This gives rational points $(x_0, \alpha) \in X_s \times Q $ satisfying
    \begin{equation*}
        \Psi(x_0, \alpha) \geq \max_{x, \alpha \in X_s \times Q} \Psi(x, \alpha) - \rho \geq \log \OPTCP - \frac{\sigma}{2} - \rho = \log \OPTCP - \sigma. \tag{using $\rho = \sigma/2$}
    \end{equation*}
    Therefore, $\Cap_{\alpha}(p_{x_0}) = e^{\Psi(x_0, \alpha)} \geq e^{-\sigma} \cdot \OPTCP$.
\end{proof}

\subsection{Rebalancing}
\begin{lemma}\label{lem:rebalance}
For fixed rational $\alpha \in \mc{P}(\M_d)$, $\max_{x \in \mc{P}(\M)} \sum_{e\in E} \alpha_e \log x_e$ can be solved in polynomial time to obtain a rational $x$. Moreover, the pair $(x, \alpha)$ is $d$-coupled.
\end{lemma}
\begin{proof}
    Note that if $\alpha_e \neq 0$, then $x_e$ cannot be $0$, otherwise the objective becomes $-\infty$. Without loss of generality, we can assume $\alpha_e > 0$ for all $e \in E$. Otherwise, we can consider the restriction of $M$ to $\mathrm{supp}(\alpha)$ and extend the solution to any basis of $M$. 

    Suppose $\alpha \in \mc{P}(\M_d)$ and define $\beta_e=\alpha_e/x_e$ with $0/0 = 0$. Since the objective is concave, $x \in \mc{P}(\M)$ is optimal if and only if $x$ maximizes $\langle \beta, y\rangle$ over $y \in \mc{P}(\M)$. Thus $\langle \beta, y \rangle \leq \langle \alpha, \mathbf{1} \rangle = d$. Therefore, the pair $(x, \alpha)$ is $d$-coupled.
    
    By the greedy algorithm, this holds if and only if $x(S) = r_{\M}(S)$ for every level set $S = \{e : x_e/\alpha_e \leq t\}$. Such an
    $x$ is given by the decomposition algorithm of Fujishige~\cite{fujishige1980lexicographically}. Set $S_0 = \emptyset$, and for $i \geq 1$, while $S_{i-1} \neq E$, let
    \begin{equation*}
        t_i = \min_{S_{i-1} \subsetneq S \subseteq E}
        \frac{r_{\M}(S) - r_{\M}(S_{i-1})}{\alpha(S \setminus S_{i-1})},
    \end{equation*}
    and let $S_i$ be the largest minimizer attaining $t_i$.
    Set $x_e = t_i \alpha_e$ for $e \in S_i \setminus S_{i-1}$. By the choice of $S_i$, we have $0 < t_1 < t_2 < \cdots$, so the level sets are exactly the sets $S_i$, and $x(S_i) = r_{\M}(S_i)$ by construction. Submodularity of $r_{\M}$ gives $x(S) \leq r_{\M}(S)$ for all $S \subseteq E$, so $x \in \mc{P}(\M)$. Each $t_i$ can be computed by submodular function minimization, and since $\alpha$ is rational of polynomial bit length, so is $x$.
\end{proof}

\subsection{Fitting external fields}
\begin{lemma}[Fitting external fields]\label{lem:fit-fields}
 Given a rational $x \in \mc{P}(\M)$ and $\sigma, \delta \in (0,1]$, one can compute, with probability at least $1-\delta$, a rational vector $\lambda \in \mathbb{Q}^E_{> 0}$ of polynomial bit length with $\log R_{\nu}$ polynomially bounded and
 \begin{equation*}
     \dkl(\mu^\star \Vert \nu ) \leq \sigma,
 \end{equation*}
 where $\mu^\star$ is the maximum entropy distribution with marginal $x$ and $\nu$ is the external field law of $\lambda$, i.e., $\nu(B) \propto \lambda^B$. The running time is polynomial in $|E|, 1/\sigma, \log(1/\delta)$, and the bit length of $x$.
\end{lemma}
\begin{proof} 
    By the bounding-box theorem of Straszak and Vishnoi \cite[Theorem~4.1]{straszak2019maximum}, there exists a near-optimal solution ${\theta}$ satisfying for $R = O(n^{3/2} \left(n + \log(n/\sigma)\right))$,
    \begin{equation*}
        \norm{{\theta}}_\infty \leq R \quad \text{and} \quad L_x(\theta) \leq \inf_{\vartheta} L_x(\vartheta) + \frac{\sigma}{4}
    \end{equation*}

    So it suffices to minimize $L_x$ over the box $[-R,R]^E$. For $\theta$ in this box, the bases-exchange walk~\cite{anari2019log} samples approximately from $\mu_\theta$ in polynomial time, so we can estimate $\nabla L_x(\theta)$ to any inverse-polynomial accuracy with high probability. Since the box and the gradients are polynomially bounded, projected gradient descent with these    estimates returns a point $\theta \in [-R,R]^E$ with
    $L_x(\theta) \leq \inf_\vartheta L_x(\vartheta) + \sigma/2$ in time polynomial in $n$, $1/\sigma$, $\log(1/\delta)$ and the bit length of $x$, with probability at least $1-\delta$.
    
    Choose positive rational numbers $\lambda \in \mathbb{Q}^E_{>0}$ such that $|\log\lambda_e-\theta_e| \leq \frac{\sigma}{2n}$ for every $e\in E$. Since $\nabla L(\theta)=\mathbb E_{\mu_\theta}[\mathbf 1_B]- x \in[-1,1]^E$, the function $L_x$ is $1$-Lipschitz with respect to the $\ell_1$-norm. Therefore,
    \begin{equation*}
        L_x(\log\lambda) \leq L_x(\theta) +\norm{\log\lambda-\theta}_1 \leq \inf_\vartheta L_x(\vartheta)+\sigma.
    \end{equation*}

    By Corollary \ref{cor:kl},
    \begin{equation*}
        \dkl(\mu^*\Vert \nu) =L_{ x}(\log\lambda)-\inf_\vartheta L_{ x}(\vartheta) \leq \sigma.
    \end{equation*}
    Finally, as $|\log\lambda_e-\theta_e|\leq \frac{\sigma}{2n}$, we have $\norm{\log \lambda}_{\infty} \leq R + 1$. So for any two bases $B, B' \in \mc{B}(\M)$, $|\log\lambda(B)-\log\lambda(B')|\leq 2r(R+1)$. Thus $\log R_{\nu}\leq 2r(R+1)$, which is polynomially bounded. All computations have polynomial running time and polynomial bit complexity.
\end{proof}

%%%%%%%%%%%%%%%%%%%%%%%%%%%%%%%%%%%%%%%%%%%%%%%%%%%%%%%%%%%%%%%%%%%%%%%%%%%%
\section{Rounding a Completely Log-Concave Distribution}\label{sec:rounding}
%%%%%%%%%%%%%%%%%%%%%%%%%%%%%%%%%%%%%%%%%%%%%%%%%%%%%%%%%%%%%%%%%%%%%%%%%%%%

Throughout this section, assume that $\operatorname{rank}(V)=d$, otherwise $\OPT = 0$, and every basis of $\M$ is optimal.

The goal is to convert a distribution on $\mc{B}(\M)$, given by a polynomial-time evaluable weight function, into a single basis whose determinant is close to the expected determinant under that distribution. We do this by the method of conditional expectations. The key observation is that the conditional expectations needed by this method can be expressed as coefficients of products of completely log-concave polynomials, and hence can be approximated efficiently.

%%%%%%%%%%%%%%%%%%%%%%%%%%%%%%%%%%%%%%%%%%%%%%%%%%%%%%%%%%%%%%%%%%%%%%%%%%%%
\subsection{Real-stable polynomials for the objective}
%%%%%%%%%%%%%%%%%%%%%%%%%%%%%%%%%%%%%%%%%%%%%%%%%%%%%%%%%%%%%%%%%%%%%%%%%%%%

We first establish the polynomial properties that make these coefficient computations tractable.
\begin{lemma}\label{lem:ar-hr}
For $r \in \mathbb{N}$, define polynomial
\begin{equation*}
h_r(y):=\sum_{\substack{T\subseteq E\\|T|=n-r}}F(E\setminus T)\,y^T.
\end{equation*}
Then  $h_r$ is a homogeneous real-stable polynomial with nonnegative coefficients. In particular, $h_r$ is completely log-concave.
\end{lemma}
\begin{proof}
    Consider the complemented determinantal polynomial $  p^{\vee}(y) = \sum_{\substack{S\subseteq E\\|S|=d}} F(S)\,y^{E\setminus S}$. By Corollary \ref{cor:complement}, applied with $x=\mathbf 1$, the polynomial $p^{\vee}$ is real-stable.

    We claim that $h_r=\frac{1}{(r-d)!}D_{\mathbf 1}^{\,r-d} \; p^{\vee}$ as shown below
    \begin{align*}
        \frac{1}{(r-d)!} D_{\mathbf 1}^{\,r-d} \; p^{\vee} = \sum_{\substack{S \subseteq E\\ |S| = d}} F(S) \sum_{\substack{U: S \subseteq U \\ |U| = r}} y^{E \setminus U}  = \sum_{\substack{T \subseteq E \\ |T| = n-r}} y^T \sum_{\substack{S \subseteq E \setminus T \\ |S| = d}} F(S) =  \sum_{|T| = n-r} y^T F(E \setminus T).
    \end{align*}
    The last equality follows from the Cauchy-Binet formula.

    Directional differentiation in a nonnegative direction preserves real stability. Thus $h_r$ is real stable. In addition, $h_r$ is homogeneous and has nonnegative coefficients, so Fact \ref{fact:polys}\ref{f:rs-clc} implies that it is completely log-concave.
\end{proof}

%%%%%%%%%%%%%%%%%%%%%%%%%%%%%%%%%%%%%%%%%%%%%%%%%%%%%%%%%%%%%%%%%%%%%%%%%%%%
\subsection{Conditional sums as polynomial coefficients}
%%%%%%%%%%%%%%%%%%%%%%%%%%%%%%%%%%%%%%%%%%%%%%%%%%%%%%%%%%%%%%%%%%%%%%%%%%%%

Let $w:2^E\to \R_{\geq 0}$ be a weight function supported on the bases of $\M$, i.e., $w(B) > 0$ if and only if $B \in \mc{B}(\M)$, and assume that its generating polynomial $g_w(y) = \sum_{S \subseteq E} w(S) y^S$ is completely log-concave.

The polynomial identities
\begin{align}
    \left[y^E\right]\,g_w(y)h_r(y) &=\sum_{B\in\mc{B}(\M)}w(B)\,F(B) \label{eq:id-1} \\
    \left[y^E\right]\,g_w(y)e_{n-r}(y) &=\sum_{B\in\mc{B}(\M)}w(B)\label{eq:id-2}
\end{align}
follow directly from the definition of $h_r$. Since $w$ is supported on bases, only sets $S=B$ with $|B|=r$ contribute.

Let $\mu$ denote the distribution on $\mc{B}(\M)$ induced by $w$, 
\begin{equation*}
    \mu(B) = \frac{w(B)}{\sum_{B' \in \mc{B}(\M)} w(B')}.
\end{equation*}

We want to estimate $\mathbb{E}_{B \sim \mu} F(B)$.
For this purpose, we now define the conditional sums that will be used in the rounding procedure. For disjoint sets $C,O\subseteq E$, let the viable set of basis be denoted by $\mc{V}(C,O) := \{ B \in \mc{B}(\M): C \subseteq B, B \cap O = \emptyset\}$.
Define 
\begin{equation*}
   W(C,O):=\sum_{B \in \mc{V}(C, O)} w(B) \qquad \text{and} \qquad  A(C,O):=\sum_{B \in \mc{V}(C, O)} w(B)F(B).
\end{equation*}
Whenever $W(C,O)>0$, define
\begin{equation*}
\rho(C,O):=\frac{A(C,O)}{W(C,O)}.
\end{equation*}
Thus $\rho(C,O)$ is the conditional expected value of $F(B)$ under $\mu$, given that the basis contains $C$ and avoids $O$, i.e., $\rho(C,O)=\mathbb E_{B\sim\mu} \left[F(B) \; \vert \; C \subseteq B, B \cap O = \emptyset\right]$. In particular, $\rho(\emptyset, \emptyset) = \mathbb{E}_{B \sim \mu} F(B)$.

For any $e \in E \setminus \{C \cup O\}$, $W$ and $A$ satisfy
\begin{align*}
    W(C, O) &= W(C + e, O) + W(C, O+e) \\
    A(C, O) &= A(C+e, O) + A(C, O + e).
\end{align*}
So, we have 
\begin{equation*}
    \max\{ \rho(C+e, O), \rho(C, O+e)\} \geq \rho(C, O).
\end{equation*}
where maximum is taken over children with $W > 0$.

The next lemma shows that both conditional sums can be approximated in randomized polynomial time.

\begin{lemma}[Estimating conditional sums]\label{lem:cond-sums}
Assume that $w$ has a polynomial-time value oracle, we have access to a basis $B_0$ with $w(B_0)>0$, and that $\log R_w\leq \Lambda$. Then, for every pair of disjoint subsets $C,O\subseteq E$ and every $\delta,\zeta\in(0,1]$, both $W(C,O)$ and $A(C,O)$ can be estimated within a factor $1\pm\delta$, with probability at least $1-\zeta$, in time polynomial in $n$, the bit length of $V$, $\Lambda$, $1/\delta$, and $\log(1/\zeta)$. Moreover, positivity of either sum can be decided deterministically in polynomial time.
\end{lemma}
\begin{proof}
    Define $U:=E\setminus(C\cup O)$. Define the following generating polynomials in variables indexed by $U$:
    \begin{equation*}
        g_{\mu_{C,O}}(y_U)=\left.\partial^C g_w(y)\right|_{y_O=0} \quad \text{and} \quad g_{\nu_{C,O}}(y_U)=\left.\partial^O h_r(y)\right|_{y_C=0}.
    \end{equation*}
    where for $S,T\subseteq U$, we have
    \begin{equation*}
        \mu_{C,O}(S)=w(C\cup S) \qquad \text{and} \qquad \nu_{C,O}(T):=F\bigl(C\cup(U\setminus T)\bigr) \one \bigl[\,|C|+|U\setminus T|=r\,\bigr].
    \end{equation*}

    By construction,
    \begin{equation*}
        [y^U]\,g_{\mu_{C,O}}(y_U)g_{\nu_{C,O}}(y_U) =\sum_{S\subseteq U, |C \cup S| = r}w(C\cup S)F(C\cup S) =A(C,O).
    \end{equation*}

    The cardinality indicator in the definition of $\nu_{C,O}$ ensures that only sets of size $r$ contribute.

    The polynomial $g_{\mu_{C,O}}$ is completely log-concave, since it is obtained from $g_w$ by differentiation and restriction. The polynomial $g_{\nu_{C,O}}$ is real stable by the corresponding closure properties (Fact \ref{fact:polys}\ref{f:inversion}) and Lemma \ref{lem:ar-hr}. Both are homogeneous with nonnegative coefficients, and hence completely log-concave.

    To obtain $W(C,O)$, we use the same construction, but replace $\nu_{C,O}$ by the cardinality function
    \begin{equation*}
        T\longmapsto \one \bigl[\,|T|=|U|-r+|C|\,\bigr].
    \end{equation*}
    Its generating polynomial is the elementary symmetric polynomial $e_{|U|-r+|C|}(y_U)$, which is real-stable. The coefficient of $y^U$ in the resulting product is exactly $W(C,O)$.

    We can therefore apply \cref{thm:coeff-counting} to estimate both coefficients. It remains to verify the existence of positive starting sets and to bound the coefficient ranges.

    For $\mu_{C,O}$, a positive starting set can be found by extending $C$ greedily to a basis of $M$ while avoiding $O$. Such an extension exists exactly when $W(C,O)>0$. For $\nu_{C,O}$, start with $C$ and greedily add elements of $U$ that increase the rank of the vector set until the rank reaches $d$. Then pad the resulting set to size $r$. This succeeds exactly when $\nu_{C,O}$ is not identically zero.
    
    Restriction does not increase the coefficient ranges for $\mu$, so $\log R_{\mu_{C,O}}\leq\Lambda$. Similarly, we now establish an upper bound on the range of $\nu$. Let $\Delta$ be a common denominator of the entries of $V$. Then $\Delta^{2d} F(B)$ is a non-negative integer for every basis $B$. So, for every $B$ with $F(B) > 0$, we have
    \begin{equation*}
        \Delta^{-2d} \leq F(B) \leq \left(\sum_{e\in B}\|v_e\|^2\right)^d.
    \end{equation*}
    The second inequality follows by Hadamard's inequality. Therefore, $\log R_{\nu_{C,O}}$ is polynomially bounded in the bit length of $V$. \Cref{thm:coeff-counting}, together with median amplification, now gives the claimed estimates.

    Finally, to decide positivity, we have $W(C,O)>0$ if and only if $C$ can be extended to a basis of $M$ avoiding $O$. Similarly, $A(C, O) > 0$ if and only if there is a basis $B$ satisfying $C\subseteq B\subseteq E\setminus O$ and $\operatorname{rank}(V_B)=d$. The latter is a matroid-intersection problem between $(M/C)\setminus O$ and the vector matroid obtained by projecting $V_U$ orthogonal to the span of $V_C$ restricted to $U$. Both tests are therefore deterministic polynomial-time computations.
\end{proof}

%%%%%%%%%%%%%%%%%%%%%%%%%%%%%%%%%%%%%%%%%%%%%%%%%%%%%%%%%%%%%%%%%%%%%%%%%%%%
\subsection{Rounding by conditional expectations}
%%%%%%%%%%%%%%%%%%%%%%%%%%%%%%%%%%%%%%%%%%%%%%%%%%%%%%%%%%%%%%%%%%%%%%%%%%%%

We can now state the rounding guarantee.

\begin{theorem}[Rounding]\label{thm:rounding}
Let $w$ satisfy the assumptions of Lemma \ref{lem:cond-sums}, and $\mu(B) = w(B) / \sum_{B' \in \mc{B}(\M)} w(B')$ be the distribution defined by $w$. For every $\sigma,\zeta\in(0,1]$, there is a randomized algorithm that returns a basis $B$ satisfying
\begin{equation*}
   w(B) > 0 \qquad \text{and} \qquad F(B)\geq e^{-\sigma} \cdot \mathbb E_{B'\sim\mu}F(B')
\end{equation*}
with probability at least $1-\zeta$. Its running time is polynomial in $n$, the bit length of $V$, $\log R_w$, $1/\sigma$, and $\log(1/\zeta)$.
\end{theorem}

\begin{proof}
    If $\mathbb{E}_\mu F=0$, return the given basis $B_0$. Otherwise, start with $C = O = \emptyset$ and maintain disjoint sets $C,O\subseteq E$ satisfying $W(C,O)>0$ and $A(C,O)>0$ throughout the algorithm. 

    The algorithm processes the elements of $E$ in a fixed order. When processing an element $e$, the two possible next states are $(C\cup\{e\},O)$ and $(C,O\cup\{e\})$. The algorithm checks for feasibility by checking $W$ and $A$ values of each branch to be non-zero. This can be done exactly by Lemma \ref{lem:cond-sums}. We can discard a branch if either $W$ or $A$ corresponding to it is $0$. As $W = 0$ implies $A = 0$, at least one branch will have nonzero $W, A$, given the current values are non-zero. If there is only one feasible branch, move to it. 

    Otherwise, use Lemma \ref{lem:cond-sums} to estimate $A(C\cup\{e\},O), W(C\cup\{e\},O), A(C,O\cup\{e\}), W(C,O\cup\{e\})$ within a factor of $1\pm \delta$ for $\delta = \sigma / 8n$. Choose the child branch with the larger estimated value of $\rho$. 

    Each estimated ratio differs from its true value by at most a multiplicative factor $b:=\frac{1+\delta}{1-\delta}$. Let $\widehat\rho_{\max}$ denote the larger estimated ratio, and let $\widehat\rho_{\mathrm{chosen}}$ denote the estimate for the selected child. The selection rule and the approximation guarantees imply
    \begin{equation*}
        \rho_{\mathrm{chosen}}\geq b^{-1}\widehat\rho_{\mathrm{chosen}}\geq b^{-2} \max\{\rho(C\cup\{e\},O),\rho(C,O\cup\{e\})\}\geq b^{-2}\rho(C,O).  
    \end{equation*}

    In particular, the selected child has positive $A$, so the invariant $A(C,O), W(C,O)>0$ is maintained.

    After all $n$ elements have been processed, every element belongs to either $C$ or $O$. Since $W(C,O)>0$, the set $C$ is a basis with $w(C)>0$, and
    \begin{equation*}
        \rho(C,O)=F(C).
    \end{equation*}
    Applying the preceding inequality at each of the at most $n$ steps gives
    \begin{equation*}
        F(C)\geq b^{-2n}\rho(\emptyset,\emptyset) =b^{-2n}\mathbb E_\mu F.
    \end{equation*}
    Since $\delta\leq 1/2$, we have $\log b\leq4\delta$. Therefore, $b^{-2n}\geq \exp(-8n\delta)=e^{-\sigma}$, which proves the desired determinant guarantee.

    At most $4n$ estimates are required. Run each estimate with failure probability at most $\zeta/(4n)$. A union bound over all calls, including the adaptive sequence of calls, shows that all estimates are simultaneously valid with probability at least $1-\zeta$. The running-time bound follows from Lemma \ref{lem:cond-sums}.
\end{proof}

%%%%%%%%%%%%%%%%%%%%%%%%%%%%%%%%%%%%%%%%%%%%%%%%%%%%%%%%%%%%%%%%%%%%%%%%%%%%
\section{Combining the pieces} \label{sec:conclusion}
%%%%%%%%%%%%%%%%%%%%%%%%%%%%%%%%%%%%%%%%%%%%%%%%%%%%%%%%%%%%%%%%%%%%%%%%%%%%

\begin{lemma} \label{lem:ax-prop}
    The $(\bx, \ba)$ derived in \cref{alg:main} are $d$-coupled and satisfy $\Cap_{\ba}(p) \cdot \bx^{\ba} \geq e^{-\varepsilon/3} \cdot \OPTCP$.
\end{lemma}
\begin{proof}
    By Lemma \ref{lem:solve-cp}, there exists rational $(x_0, \ba) \in \mc{P}(\M) \times \mc{P}(\M_d)$ such that $\Cap_{\ba}(p_{x_0}) \geq e^{-\varepsilon/3} \cdot \OPTCP$. Using this fact along with Lemma \ref{lem:rescaling}, we know that 
    \begin{equation*}
        \log \Cap_{\ba}(p) + \max_{x \in \mc{P}(\M)} \langle \ba, \log x \rangle =  \max_{x \in \mc{P}(\M)} \log \Cap_{\ba}(p_x) \geq \log \OPTCP - \varepsilon/3.
    \end{equation*}
    So it suffices to solve $\max_{x \in \mc{P}(\M)} \langle \ba, \log x\rangle$, which, using Lemma \ref{lem:rebalance} can be solved exactly in polynomial time to obtain rational $\bx$ such that $(\bx, \ba)$ are $d$-coupled and $\Cap_{\ba}(p)\cdot {\bx}^{\ba} \geq \Cap_{\ba}(p_{x_0}) \geq e^{-\varepsilon/3} \cdot \OPTCP$.
\end{proof}

\begin{proof}[of \cref{thm:algorithm}]
    If no $S \in \I_d(\M)$ has $\det(V_S) \neq 0$, then $\OPT = 0$, so any basis is optimal and Step 1 of \cref{alg:main} is correct.

    Lemma \ref{lem:ax-prop} shows that the pair $(\bx, \ba)$ derived in Steps 2-3 of \cref{alg:main} is $d$-coupled and satisfies
    \begin{equation}
        \Cap_{\ba}(p) \cdot {\bx}^{\ba} \geq e^{-\varepsilon/3} \cdot \OPTCP \label{eq:ax-dash}
    \end{equation}
    Let $\mu^\star$ denote the maximum entropy distribution on $\mc{B}(\M)$ with marginals $\bx$. Using Lemma \ref{lem:fit-fields} with $\sigma = \eps/3$ and $\delta = \zeta/2$, one can find $\lambda \in \R^E_{> 0}$ such that the distribution $\nu$ on $\mc{B}(\M)$ with $\nu(B) \propto \lambda^B$ satisfies $\dkl(\mu^\star \Vert \nu) \leq \varepsilon/3$.

    The generating polynomial of $\nu$ is completely log-concave by Fact \ref{fact:polys}\ref{f:bases} and $\mu^\star$ has marginals $\bx$. 
    So using \cref{thm:main}, we have
    \begin{equation}
        \sum_{B \in \mc{B}(\M)} \nu(B) F(B) \geq e^{-2d-\eps/3} \cdot \Cap_{\ba}(p) \cdot {\bx}^{\ba} \geq  e^{-2d-2\eps/3} \cdot \OPTCP, \label{eq:intermediate}
    \end{equation}
    where the last inequality follows from equation \eqref{eq:ax-dash}.

    Define $w: 2^E \to \R_{\geq 0}$ as $w(B) = \lambda^B \cdot \one[B \in \mc{B}(\M)$. Then $g_w = \nu$ is completely log-concave, $w(B) > 0$ exactly on bases because $\lambda > 0$, $w$ has a polynomial-time value oracle, and a basis $B_0$ with $w(B_0) > 0$ can be found greedily. By Lemma \ref{lem:fit-fields}, $\log R_{\nu}$ is polynomially bounded. So, we can apply \cref{thm:rounding} with $\sigma = \varepsilon/3$ and failure probability $\zeta/2$. It returns a basis $B$ with
    \begin{equation*}
        F(B) \geq e^{-\varepsilon/3} \mathbb{E}_{B' \sim \nu}[F(B')] \geq e^{-2d-\varepsilon} \cdot \OPTCP,
     \end{equation*}
    where the last step is \eqref{eq:intermediate}. By a union bound, the algorithm succeeds with probability at least $1-\zeta$. The running time is the sum of the bounds in Lemma \ref{lem:solve-cp}, Lemma \ref{lem:rebalance}, Lemma \ref{lem:fit-fields}, and \cref{thm:rounding}.
\end{proof}

%%%%%%%%%%%%%%%%%%%%%%%%%%%%%%%%%%%%%%%%%%%%%%%%%%%%%%%%%%%%%%%%%%%%%%%%%%%%
\appendix
%%%%%%%%%%%%%%%%%%%%%%%%%%%%%%%%%%%%%%%%%%%%%%%%%%%%%%%%%%%%%%%%%%%%%%%%%%%%
%%%%%%%%%%%%%%%%%%%%%%%%%%%%%%%%%%%%%%%%%%%%%%%%%%%%%%%%%%%%%%%%%%%%%%%%%%%%
\section*{Use of AI tools}
%%%%%%%%%%%%%%%%%%%%%%%%%%%%%%%%%%%%%%%%%%%%%%%%%%%%%%%%%%%%%%%%%%%%%%%%%%%%
The author used AI tools, including Claude (Anthropic), in developing the ideas and proofs in this paper, and in drafting, checking and editing the text. In particular, the proofs in \cref{sec:params} were written with substantial AI assistance. The author has reviewed all the arguments and takes full responsibility for the content of the paper.

\printbibliography

\end{document}